\documentclass[letterpaper]{article}

\usepackage{natbib,alifeconf}  
\usepackage{url,hyperref}

\usepackage{booktabs}

\usepackage{amsmath}

\usepackage{cleveref}

\usepackage{epsfig}
\usepackage{algpseudocode}
\usepackage{algorithm}
\usepackage{tikz} 
\title{Procedural 3D Alien Skeleton Design and an Exploratory Evolutionary Game-Theory Model
}

\author{Ismail Kazmi $^1$ and The Anh Han $^1$ \\
\mbox{}\\
 $^1$ School of Computing, Engineering and Digital Technologies, \\Teesside University, Middlesbrough, UK\\
  } 

\begin{document}
\maketitle

\begin{abstract}
This paper presents a prototype with two components: a procedural modelling tool for generating and manipulating diverse 3D creature skeletons, and a separate Evolutionary Game Theory (EGT) model that simulates competition for resources in a user-defined environment. The tool provides artists with an interactive way to explore and modify creature designs, while procedural generation reduces the need to model each body feature manually. The EGT model illustrates how competition and resource consumption can be represented in a simplified survival scenario. It is not used to validate the biological or functional plausibility of the generated creatures. We describe the prototype, report preliminary feedback and results, and discuss its limitations and directions for future work.

\end{abstract}

\section{Introduction}
3D alien creatures have shown increasing importance and ubiquity in games and movies. The development pipeline of 3D creatures usually starts with creating conceptual creature sketches or low resolution polygonal models. These are then passed through a refinement process where artists add more details to the models to give them an organic appearance. Traditionally, the process of generating a creature requires the artists to do extensive research by studying the anatomies of various living creatures and then modelling these creatures using 3D modelling software in a modular fashion, to achieve an aesthetically viable creature. Unfortunately, modern 3D modelling products have a steep learning process. Moreover, artists are required to create several different versions of a creature to showcase to the game/movie director during which many 3D models/concepts end up getting deprecated, resulting in loss of productivity. Creature generation is therefore a \textit{\textbf{labour-intensive process}} while there is a significant shortage of \textbf{\textit{Creativity Support Tools}} (CST) for creature development. The creativity solely results from the laborous effort of artists and technology plays a limited role during the creative brainstorming process. \citep{shneiderman2002creativity}has argued that CSTs will accelerate innovation in many domains akin to how sewing machines facilitated fashion and telescopes sped up new discoveries in astronomy.

To bridge this gap, herein we propose and demonstrate a system capable of generating large quantities of conceptual creature models in a heavily automatic fashion and then uses principles from evolutionary game theory \citep{hofbauer:1998mm,maynardsmith:1989bo,sigmund:2010bo} to identify the suitability of the creature to survive in a given environment. 

Biodiversity has created an enormous number of creatures on our planet with diverse anatomies \citep{wilson1999diversity}. Some creatures have more limbs than others, while others have unique body parts, such as tails, fins, horns, and tentacles, that are absent in a different class of creatures \citep{shubin1997fossils}. This anatomical diversity is mainly guided by the DNA of creatures, with varying gene expressions and DNA mutations leading to varied anatomical features \citep{meyer2013evolution}. DNA can thus be considered as a feature vector for a creature's anatomy. Our system draws inspiration from this aspect of the DNA, and allocates a feature vector to each creature, which encodes an entire skeletal dictionary of modelling parameters that affect the overall shapes of the skeletal body parts. Moreover, this anatomical variation has long served as an inspiration for creature artists and Artificial Life researchers. For example, \cite{bedau2007artificial}  argued that artificial life can be deeply understood by studying all life on Earth. 

On the other hand, Evolutionary Game Theory (EGT) has been proven to be a powerful mathematical and simulation framework to study evolution and biodiversity of behavioural strategies or biological traits in an evolving population \citep{hofbauer:1998mm,maynard-smith:1964to,perc2017statistical,HanBook2013,adami2016evolutionary,DuongHan2016}. 
The fundamental principle of EGT is frequency dependent. Considering a population of different individuals having different strategies/phenotype, individuals interact with each other and gain a payoff/reward. 
 The accumulated payoff obtained from interactions  defines individual fitness. Following the evolutionary principle of survival of the fittest,  fitter players (with higher fitness) reproduce more, enabling their strategy/trait to spread in the population.  In our system, we propose to use EGT as a formal framework to design and implement an engine that automatically selects the most evolutionarily fit  creature(s) to the environment  the creatures are intended for (e.g. games, movies). 

\begin{figure*}
    \centering
    \includegraphics[width=0.75\linewidth]{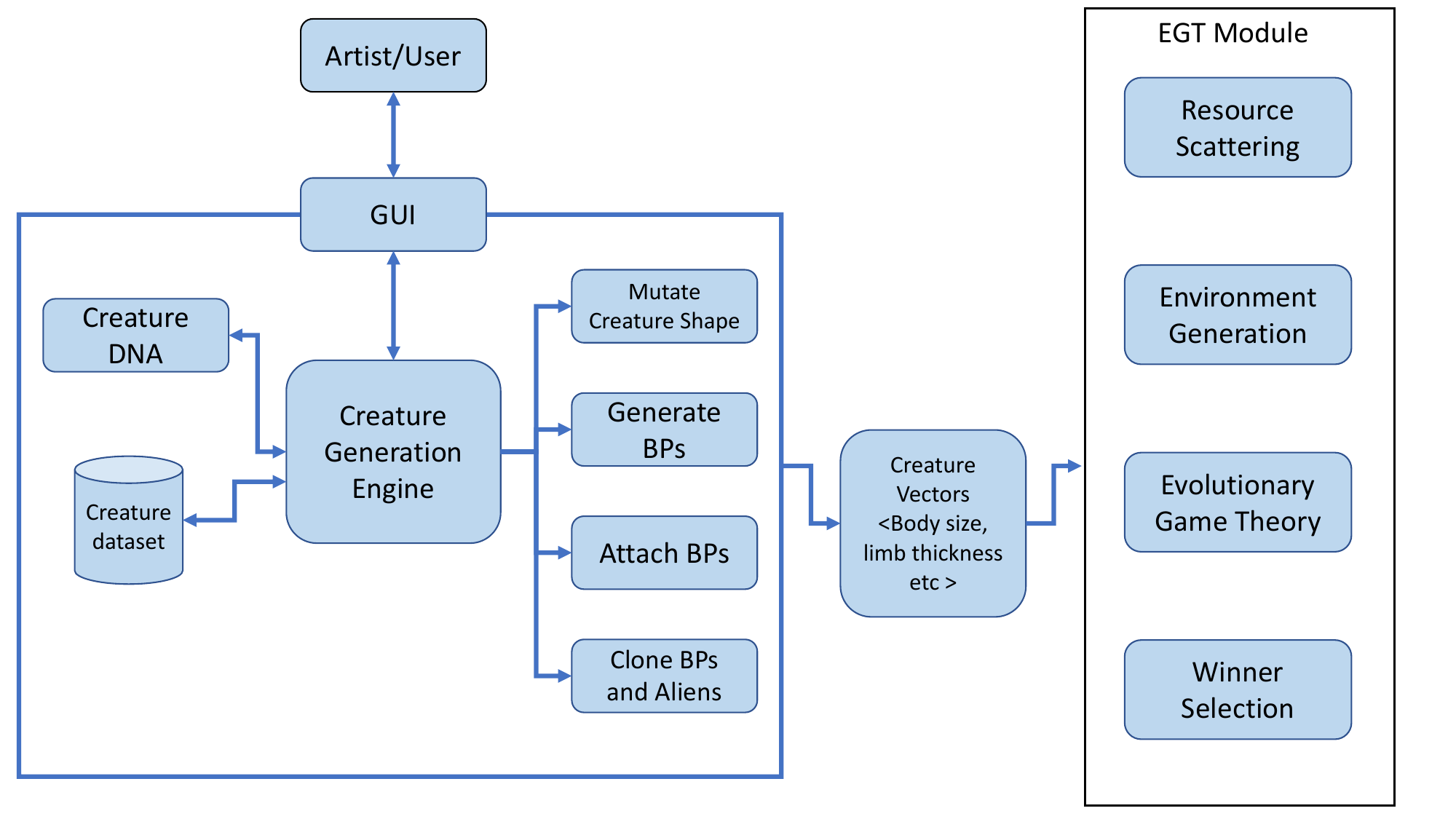}
    \caption{The system consists of two components: (1) \textbf{Creature Generation Engine} (left frame)  generates a set of creatures given  users' input. The generated creatures vectors indicate creature features' values such as body size and number of limbs.  (2) \textbf{Evolutionary Game Theory Module} (right frame)  selects  the  most evolutionarily fit creatures.  }
    \label{fig:overall-system}
\end{figure*}

The system we propose in this paper is guided by the vision that content generation for games/movies needs to become more autonomous through leveraging the power of procedural modelling, and AI techniques.
The overall system consists of two components: (1) Procedural Creature Generation Engine which generates a set of creatures; (2) Evolutionary Game Theory Module which selects from the generated set those creatures that are evolutionarily viable.  Figure \ref{fig:overall-system} provides a summary of our  system overview. 

The first component has been designed and implemented, described below.  For the second component, we study an EGT model describing the evolution of  creature body sizes in a limited resource  environment, as a proof-of-concept. 

Overally, this paper presents an interactive prototype for generating and editing 3D creature skeletons, alongside a simplified evolutionary game-theory model of competition between two body-size strategies. These are separate proof-of-concept components; the EGT model does not evaluate or select creatures produced by the prototype.
 
\section{Previous Work}
Creature artists generate concept art that is heavily inspired from bizarre natural organisms. Often these organisms are found at the microscopic level such as fungal bacteria \citep{Taggart2021}. Some creatures are found at the bottom of the oceans, while others are found deep inside the earth. Harnessing science to generate art has long been a fascination of scientists and artists alike. \cite{bishop2018annhilations} explored how visual effects creators drew inspiration for creatures from electron microscope imagery of microscopic organisms and mathematical shapes, for the movie ‘Annihilation’ .

In the past, procedural generation of creatures has mostly been pursued either as a hobby or as experimental research. The existing computerised systems and literature from the past four decades suggest that scientists have used an amalgamation of techniques to achieve plausible and believable creature shapes that can be considered of artistic appeal. However, the theoretical foundations of modern computerised systems have existed for more than a century.  The classical work \citep{thomson1917growth} explores the variation of shapes of living organism in relation to the mathematical and physical laws of nature. This work provides considerable insight about the repetitive patterns found in the shape of living organisms, some of which can be explained using mathematics. \cite{lindenmayer1968mathematical} explored the growth of plants using mathematical models, and presented a novel system called L-systems. The most vital and attractive part of his work was to write the rules to generate a more complex plant from a simple one. This work has become the foundation for the several modern procedural modelling systems including organic (plants and creatures) and robotic models.
One of the earliest experiments on procedural and evolutionary creature design was presented by Richard Dawkins \citep{dawkins1996blind}. Here he presented a graphical system to generate creatures in segmented fashion, which followed a set of rules (termed as genes) to mutate and enhance the shape, while also incorporating symmetry to the shapes. Genetic Algorithms are among  the most frequently used techniques in procedural generation, due to its property of mutating and evolving entities over a sequence of generations to produce better results.
The classical computerised system for creature shapes, locomotion and survival tactics using Genetic Algorithms (GA), was developed by Karl Sims, originating from his seminal work ‘Evolved Virtual Creatures’  \citep{sims1994evolving}. Sims represented each creature using a directed graph, which served as a DNA for the creature that contained its developmental instructions for its growth and overall shape. The system also allocates a nervous system to the creature, to allow the system to learn to move and engage in a resource consumption competition against another creature. The creature’s shape along with its nervous system then goes through a series of mutations and evaluated against a fitness function to identify the survivability of the creature. Despite its sophistication, this system is not intended to generate elaborate and aesthetically attractive creatures, with very limited skeletal body parts. Sims work has subsequently given rise to a number of interesting efforts most notably \citep{lessin2014adopting}, \citep{chaumont2007evolving}, and \citep{lassabe2007new}.
It is worth reviewing Spores  \citep{davidson2009well}, a game which was developed by Maxis as a procedural creature generation toolkit. Every creature is represented via a DNA, and a cell act as its basic building, which evolves into a more complex life-form capable of creating clans and societies. The game allows the users to combine several pre-existing body parts from a catalogue and combine these in a random fashion to generate a unique creature. A similar approach using Genetic Algorithms to generate large amounts of creature skeletons was used in \citep{hudson2013creature}, in which the body parts were represented as geometric primitives such as cylinders. Despite being able to generate a large variety of bipedal and quadrupedal creatures, this tool is very limited with the support it provides to the artist to manipulate the body parts of the skeletons.
\cite{guo2014creature}  proposed a system which can generate many creatures from a small set of basic shapes. The system uses a custom build shape grammar, which governs the evolution of a simple creature into a complete monster. The basic difference between this system and ours is that our system generates the basic body parts automatically instead of using a dataset of shapes. Some limitations of their system are that it requires a data set to work with and lacks the quality of uncertainty in shapes that is often found in nature.

The research reviewed above either deals with creature design from a pure locomotive and survival perspective, or produces models that are combination of pre-existing models. After examining the creature design process of several artists, we  observed that most artists generated their own unique ideas of body parts from scratch, with uncertain skeletons, to which they add further detail to realise the final shape. This idea of uncertainty is what we have attempted to pursue, with the hope that it will eventually result in greater appeal of diverse creatures. Indeed, Bobby Rebholz, a leading creature artist has explained his process of creature design, which supports the importance of building a skeletal structure of the creature, with very few muscular formations  \citep{Rebholz2022}. The research reviewed above surprisingly lacks the procedural generation of skeletal structures of creatures, and thus our system aims to bridge this gap by generating diverse creature skeletons and providing tools to manipulate the skeleton body parts in a semi-automatic fashion. Moreover, we have   explored the survival traits of creatures based on their skeletons using EGT techniques. We believe that this process will enhance the creative imagination of artists, when designing creatures from scratch.

\section{Procedural Generation Engine}
Our Procedural Generation Engine draws inspiration from the most pivotal stages of the creature design process (Figure \ref{fig:overall-system}).  It is mainly divided into two sub-systems. The first is the Skeletal Design Module (SDM), that allows the artist to generate and modify the skeleton of the creature. The second is the Muscle Design Module (MDM), that enables the artist to add muscles to the skeletal body parts thus generating the complete shape and appearance of the creature. 

\subsection{Skeleton Design Module (SDM)}
The SDM is responsible for generating the skeletal structure of the creatures. The main idea behind this module is to generate an initial skeleton containing the larger skeletal body parts (backbone, upper and lower limbs, rib cage, and skull) procedurally, and providing GUI tools to the artist to apply and view modifications of the body parts to achieve a more refined version of the skeleton. The final goal of SDM is to achieve substantial diversity and moderate complexity in creature skeletal shapes, quickly and playfully, ready to be explored further by adding muscles over the skeletons.

\subsection{Creature Skeletal Anatomy}
\subsubsection{Joints and Bones.} 
\begin{figure}[t]
    \centering
    \includegraphics[width=0.6\linewidth]{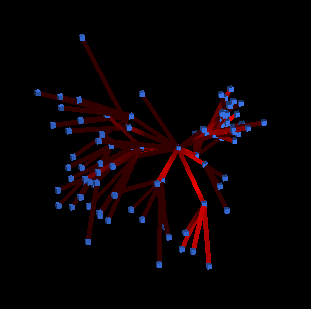}
    \caption{Joints (blue) and Bones (red) modelled by our system that act as building blocks for a creature’s skeleton.}
    \label{fig:1}
\end{figure}

The creature’s skeleton generated by the SDM is purely composed of joints and bones. These two fundamental body parts acts as the basic building blocks for the larger body parts such as backbone. Each joint and bone are composed of one or more cuboids called cells. Figure \ref{fig:1} shows a skeleton highlighting the Joints (blue) and Bones (red). In the section - Joints Arrangement Trends, we will discuss how joints are laid out to create a skeletal body part.

\subsubsection{Creature DNA.}
The idea of DNA guided shape generation is inspired by nature, where all biological creatures possess a DNA that encodes their anatomical features, as well as abnormalities and mutations. The DNA parameters enable the system to specify the overall shape of the creature’s skeleton, for instance the number of lower limbs, the shape of each lower limb, the size and thickness of the backbone etc. The range of values of parameters that can be selected for the DNA are defined in a DNA Ruleset, which is again a collection of several parameters related to the DNA parameters. The ruleset is composed of several features relevant for all types of creatures and their skeletal and muscular body parts, and the DNA is generated from selecting random values of these features. We have designed several algorithms to generate the skeletal structure of the creature, that are discussed in  Creature Modelling Process sub-section.

\subsection{Creature Modelling process}
Here we discuss the various tools provided by our system for creature modelling.

\subsubsection{Initial skeleton generation.}
\begin{figure}[t]
    \centering
    \includegraphics[width=\linewidth]
    {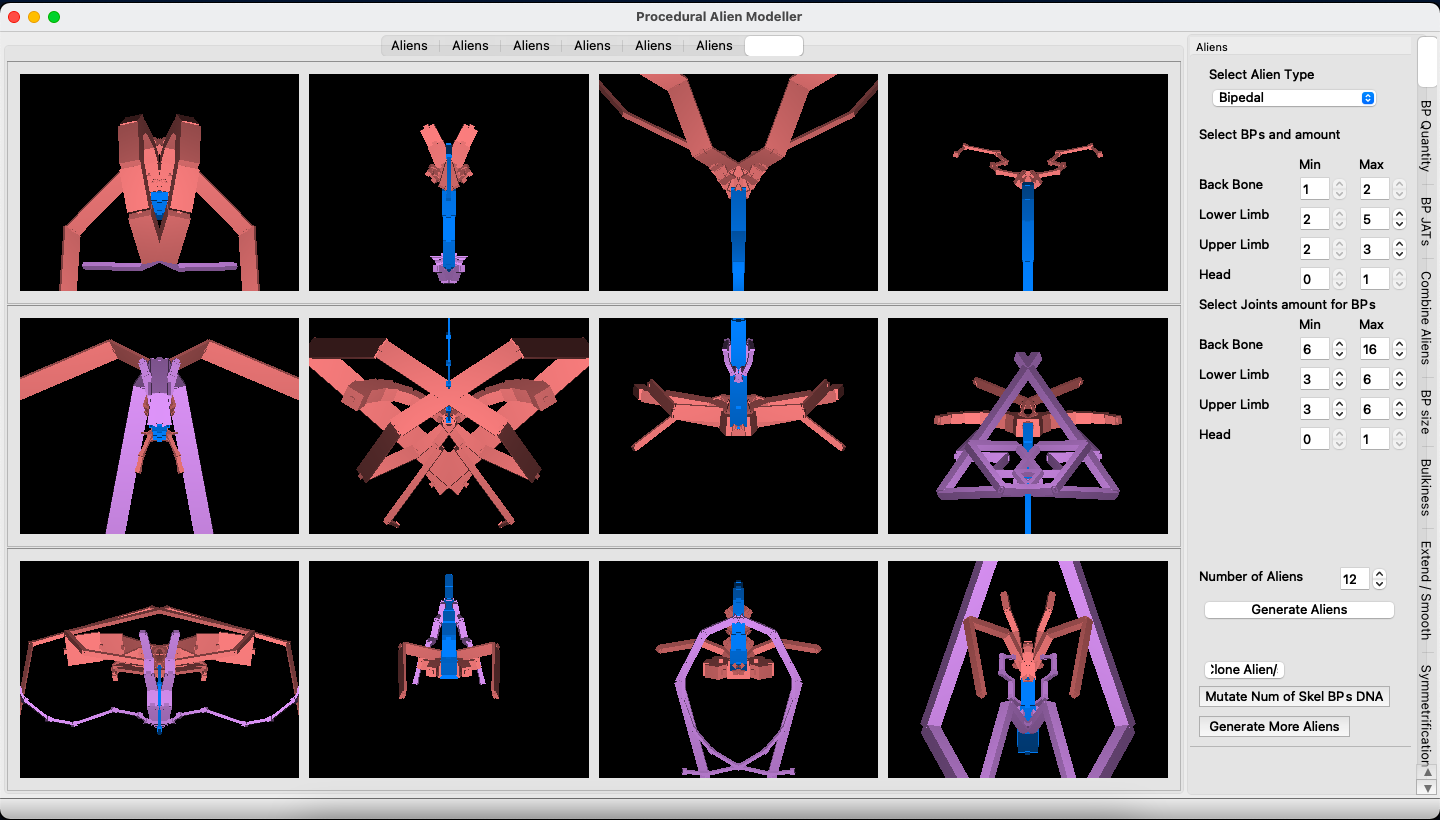}
    \caption{System GUI showing the automatic generation of creature skeleton. Blue coloured body parts represent backbone, orange coloured body parts represent lower limbs, while purple coloured body parts represent upper limbs.}
    \label{fig:2}
\end{figure}

The system initially presents the artist with a set of options for parameter specification, including the type of creature, the number of body parts, and the number of joints of the body parts (Figure \ref{fig:2}). The artist can choose between the minimum and maximum range for the number of lower limbs, and upper limbs that a creature can have. The artist also specifies the number of creatures
to be generated. The system uses a pseudo-random number generator to choose a value within this range that specifies the final number for a particular body part. These initial values are updated in various data structures of the DNA, which the system then uses as inputs to the skeletal generation algorithm. This results in generating many skeletons of the same type of creature with differing number of body parts. At this stage, the system automatically specifies the joints arrangement trend (JAT) of the joints. The pattern specifies the overall shape of the Body Part such as its curvature and length. JATs are discussed in more detail in the next section.
Figure \ref{fig:2} shows the first window of the system and the right panel containing the modelling ranged parameters that the artist can specify. After the artist is happy with their choices, they instruct the system to generate the creatures, following which the system generates a variety of skeletons and displays these as thumbnails.

If the artist is not satisfied with the creatures being displayed in the thumbnail, they can instruct the system to generate a new set of creatures by pressing the ‘Generate More creatures’ button, at the bottom of the panel.

\begin{figure}[t]
    \centering\includegraphics[width=0.8\linewidth]{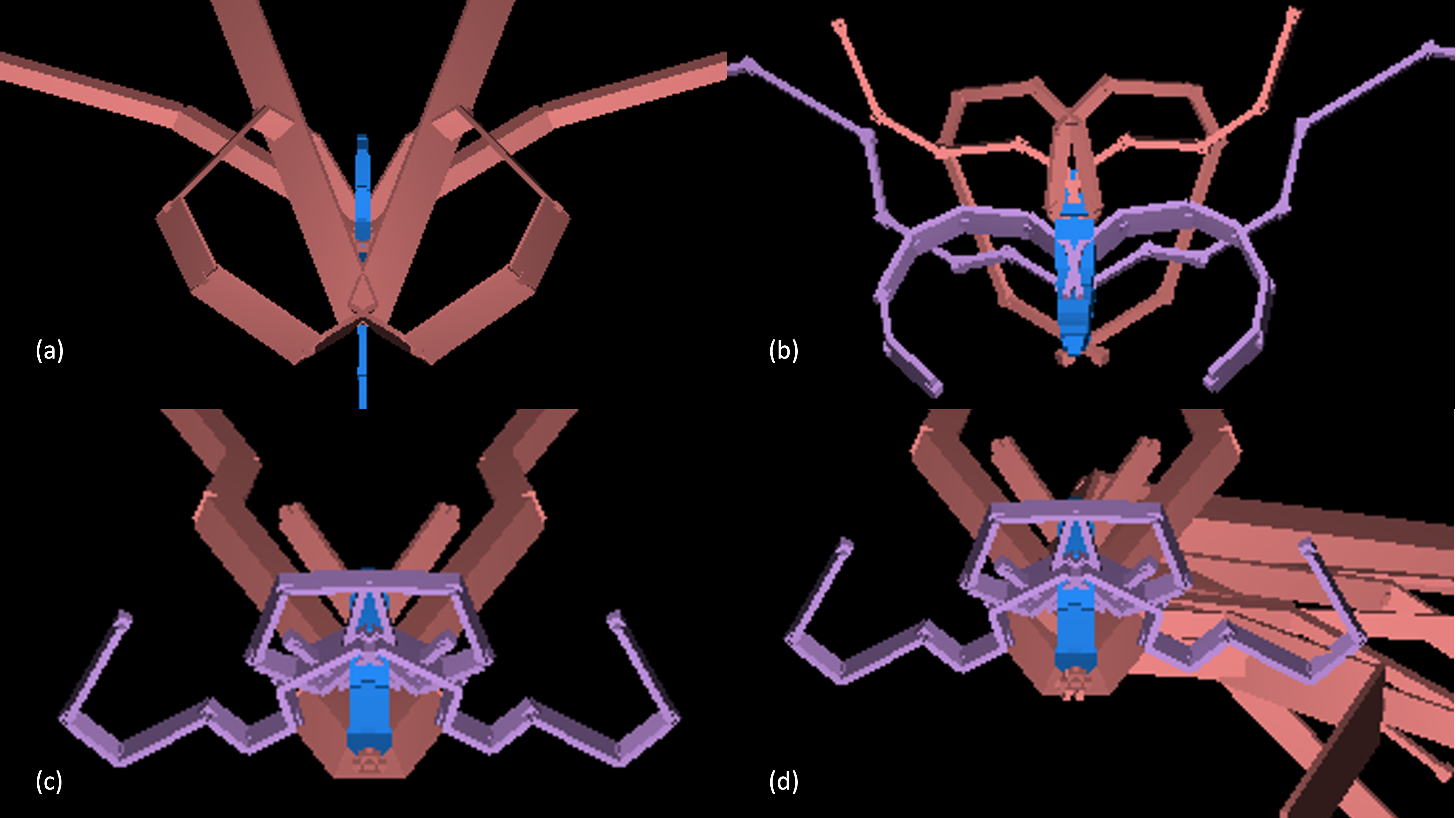}
    \caption{(a) and (b) show two different creatures with different arrangements of the joints of the body parts. (c) and (d) show a creature with more lower limbs added to it.}
    \label{fig:4}
\end{figure}

\begin{figure}[t]
    \centering
    \includegraphics[width=0.9\linewidth]{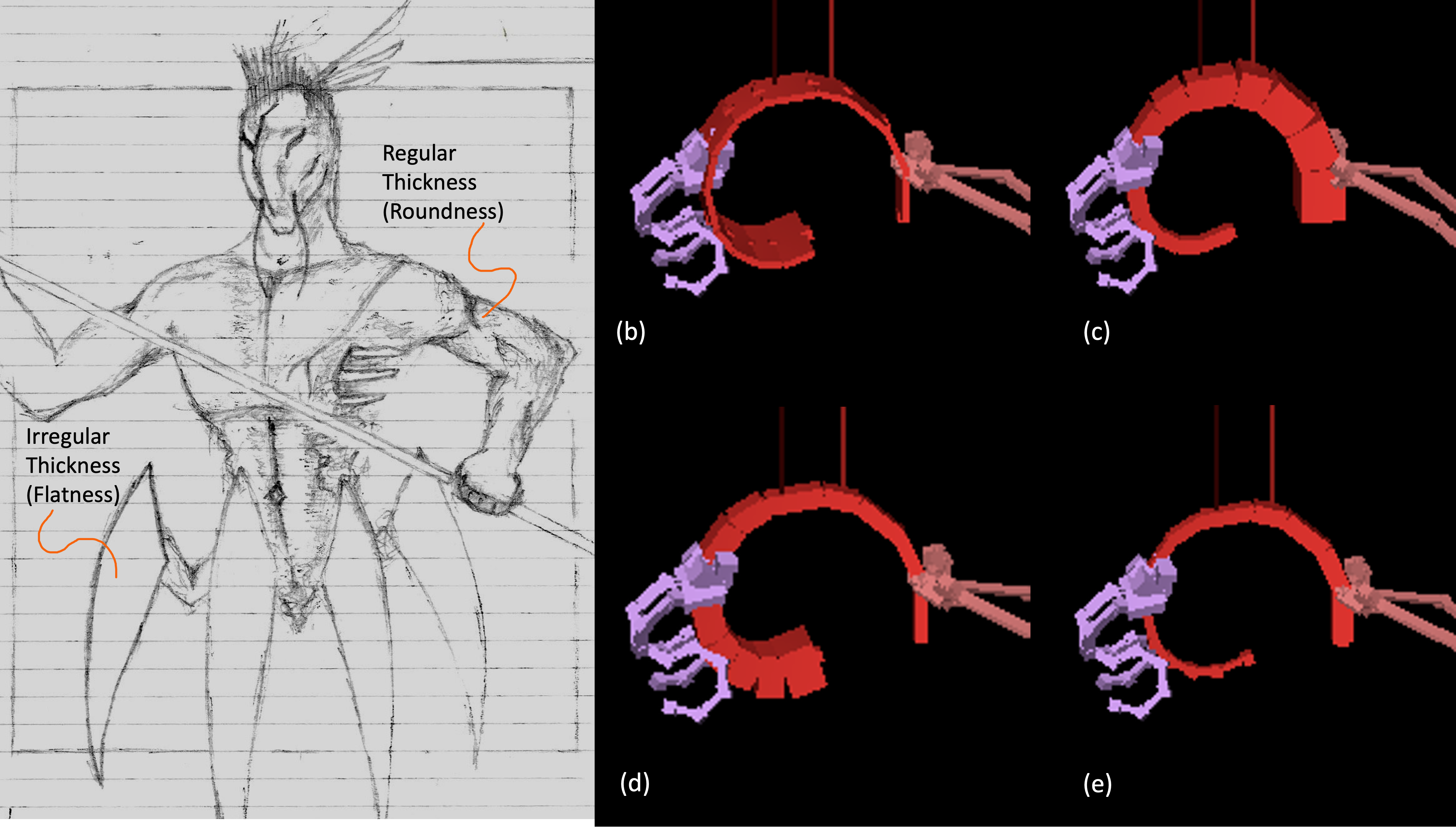}
    \caption{(a) Different types of body part bulkiness apparent from the creature’s body, such as lower limbs (labelled - Irregular Thickness), which are flat. 
[Sketch illustrated by the author]. (b), (c), (d), and (e) show varying bulkiness trends possible via our system: (b) irregular bulkiness or flatness, (c) regular bulkiness, (d) regular bulkiness reversed, and (e) bulkiness being decreased.} 
    \label{fig:5}
\end{figure}

\begin{figure}[t]
    \centering
    \includegraphics[width=0.9\linewidth]{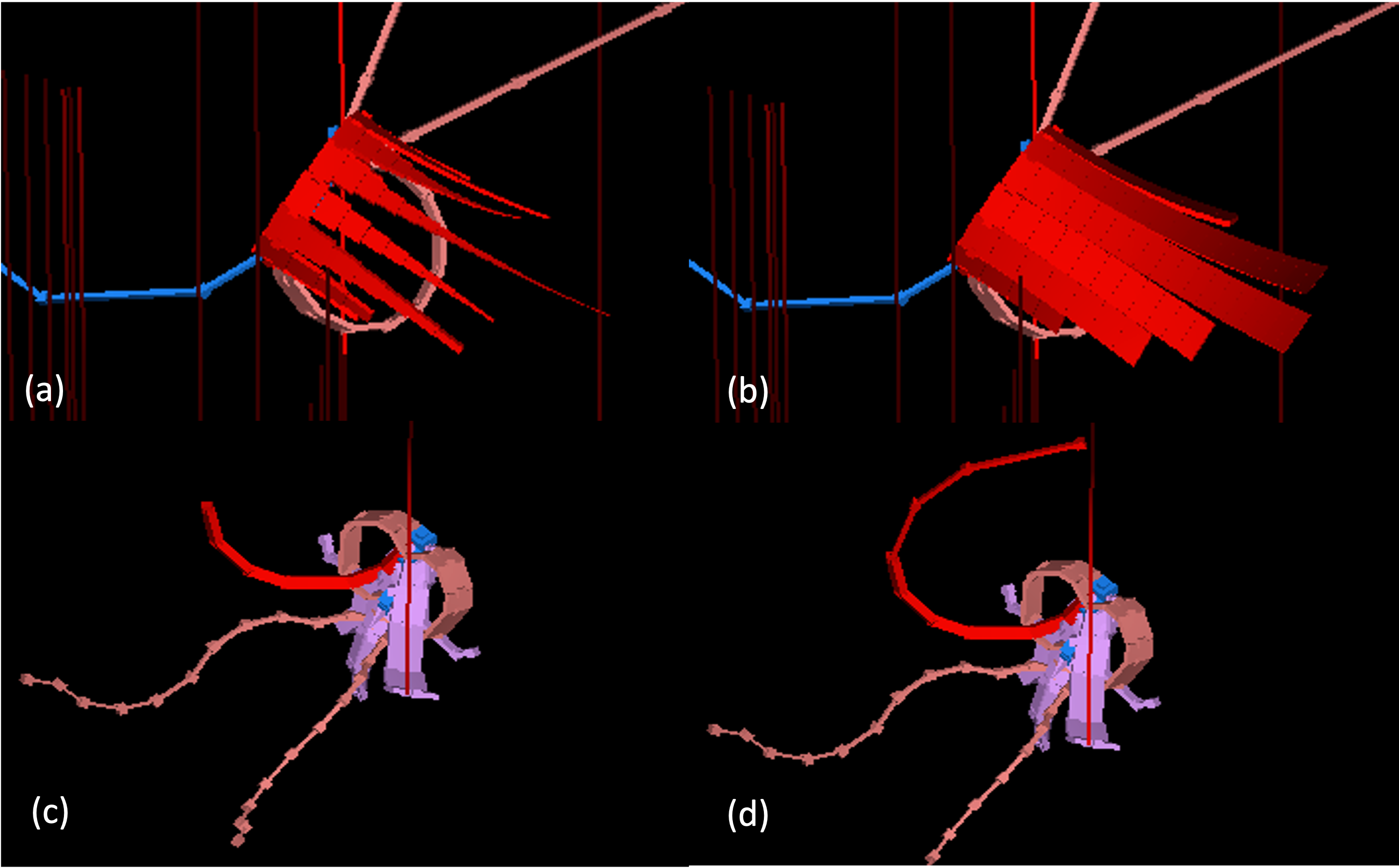}
    \caption{(a) Extrusions being applied to a body part, and (b) extrusions are modified. (c) and (d) show a body part (in red) extended with appending more joints to it.}
    \label{fig:6}
\end{figure}

\subsection{Skeleton Generation Algorithms}
\subsubsection{Joints arrangement Trends (JAT).}
The joints of the body part are arranged in sequential fashion, and two adjacent joints serve as the end joints of a bone. This arrangement was inspired from nature where we observe that most invertebrates are composed of skeletal body parts that are formed of a sequence of bones (forelimbs, hindlimbs, etc). It is also worth observing that these skeletal body parts are rarely laid out in a perfectly straight line, but form a curve or wavy pattern, with different lengths of bones. We have designed algorithms for generating a skeletal body part with diverse joints’ arrangements that can depict several shape formations such a curvy shapes, wavy shapes, and straight shapes. The joint’s arrangement specifications are stored in the DNA, which our system uses to accomplish the final arrangements. In Algorithm \ref{alg1} we provide a pseudo-code of generating a skeletal body part, which essentially uses this specification to find the positions and orientations of the joints, and then connects them with bones. Consequently, this algorithm can be used to generate a wide variety of body parts shapes.

 \begin{algorithm}
    \caption{Compute joints’ locations based on the parameters defined in the DNA.}\label{alg1}
     \textbf{Input} list of joints, DNA of body part.\\
     \textbf{Output} Joints locations (3D positions). \\
    \textbf{Begin} 
    \begin{itemize}
      \setlength\itemsep{-0.3em}
        \item Create a lineage of joints for this body part using parent child relationships. Call this Jnt2JntRelations.
        \item Pick up a root joint, which is the first joint in the Jnt2JntRelations lineage.
        \item Set the root joint as the first parent joint.
    \end{itemize}

    \textit{For each child joint of this parent joint}
    \begin{itemize}
    \setlength\itemsep{-0.3em}
        \item Calculate the final energy of the child joint based on its energy trend specified in the DNA.
        \item Calculate the final angle of the child joint based on its angle trend specified in the DNA.
           \item Calculate the final position/location of the child joint based on the final energy and angle of the child joint.
           \item Set the child joint as the parent joint.
    \end{itemize}
 \textbf{End} 
    \end{algorithm}

\subsection{Skeleton Manipulation Tools}
After the system generates an initial skeleton, it is presented to the artist for further manipulation. Our system provides a plethora of tools through its GUI to manipulate the creature skeleton, which we discuss below.

\subsubsection{  Changing the number of body parts.}
After the creature skeletons are generated, the artist can select a set of creatures, which they find aesthetically interesting for further modification. One such modification is to change the number of a particular body part type, for example upper arms. Within the BP Quantity tab in the right panel, the artist can simply select the type of body part from the list, and a range of additional body parts to be added. The system then generates and adds new body parts to the creature. The attachment of body parts to the backbone happens in a random fashion. The artist can also instruct the system to remove body parts. Figure \ref{fig:4} shows an example of increasing the body parts.

From our observations, this random modification of the number of body parts can be useful for artists who wish to transform a creature from one type to another, for example transforming a bipedal creature to an aquatic or octa-pedal creature. In future we aim to design better algorithms to smoothly transform from one creature type to another. 

\subsubsection{ Body part bulkiness/thickness modification.}
Bulkiness of a body part defines the thickness and flatness of the bones of the body part. We have included this feature because many artists are interested in creating creatures that have body parts with varying amounts of thickness and flatness. As illustrated in Figure \ref{fig:5}, the head and one of the forelimbs of the creature have irregular thickness, which we call ‘flatness’ for brevity. Regular thickness can be considered as thickness whose cross section is close to a regular polygon or circle. There are three different types of bulkiness provided by our system, 1) descending bulkiness, 2) ascending bulkiness, and 3) varying bulkiness. The descending bulkiness reduces the thickness of a body part from its root joint to its last joint, while the ascending bulkiness has the opposite effect. The varying bulkiness varies the bulkiness throughout the body part, that is a combination of ascending and descending bulkiness, which is done in a random fashion by the system.
Currently using 3D modelling software like Maya, 3Ds Max and ZBrush, artists need to use several tools to achieve different bulkiness of a body part. Our system provides tools that allow the artists to change the type of bulkiness instantaneously. Moreover, the artist also has the freedom to increase or decrease the overall bulkiness of a body part. The skeleton DNA stores all the information for the bulkiness of a body part, which undergoes modification whenever the artist chooses to change the bulkiness. The bulkiness algorithm employed by our system uses a simple scaling matrix to scale all the bones specified in the DNA.

\subsubsection{Body part extrusion (Densification).}
Creature artists like experimenting with interesting modifications of creatures, by enhancing and exaggerating their skeletal body parts.
Our system provides tools that allow artist to see a similar effect by extruding out the skeletal body parts, resulting in interesting shapes. Through changing a few input parameters, our system can generate extrusions over the skeletal body parts, resulting in skeletons that resemble seashells, crab exoskeletons, turtle shells, and ribcage etc. The artist can also increase or decrease the spikiness and the curvature of the extruders, which can be used to explore shapes like dragon wings, ribs etc. Some results are shown in Figure \ref{fig:6}.

\subsubsection{Body part Smoothness.}
\begin{figure}[t]
    \centering
    \includegraphics[width=0.9\linewidth]{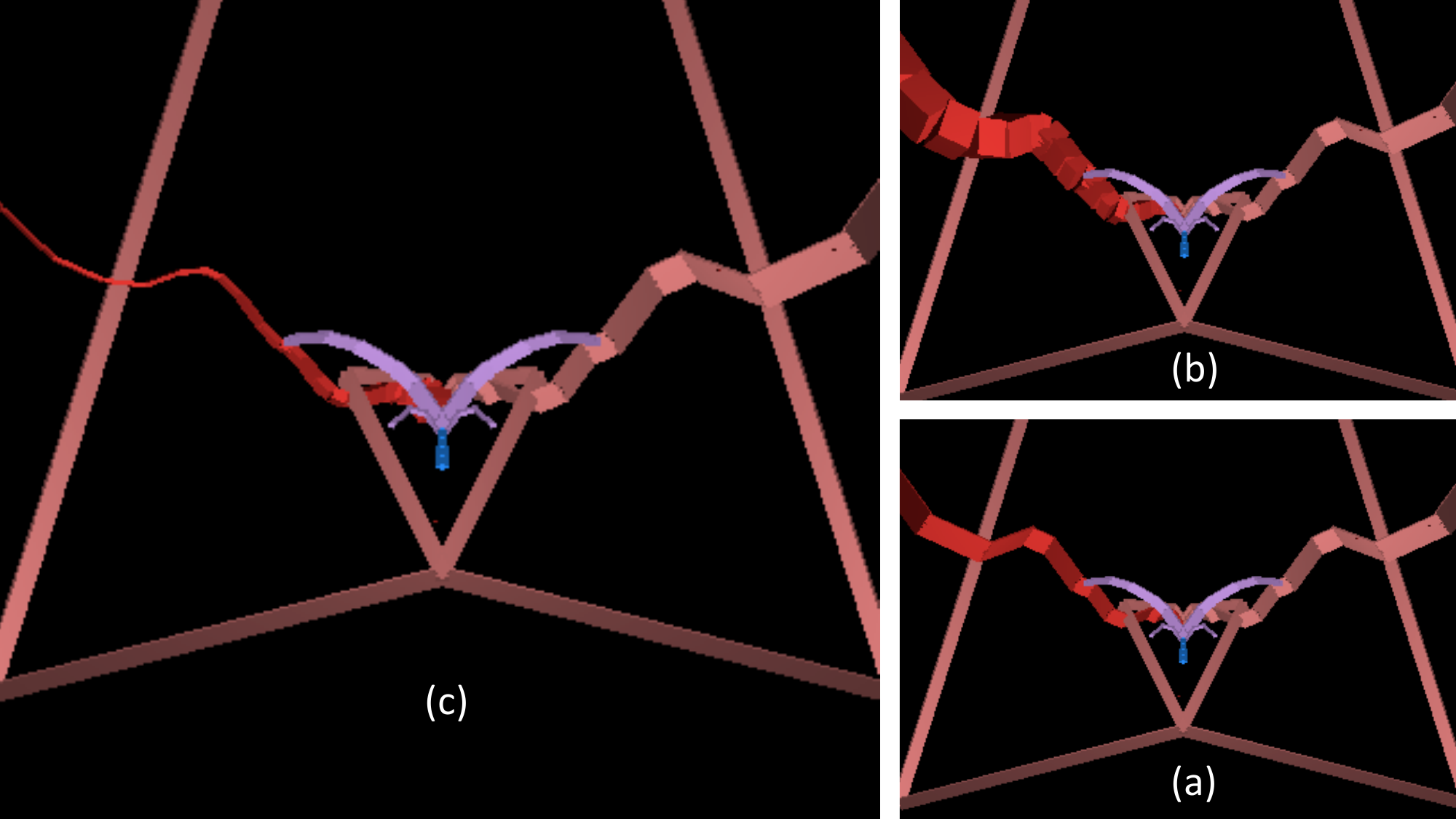}
    \caption{(a) a body part selected in red, which has been smoothed in (b) and (c)}
    \label{fig:7}
\end{figure}

Our system also provides tools to smoothen a body part to give it a more organic appearance. Smoothness is an important feature of our system as it allows artists to give a higher organic appearance to the body part (Figure \ref{fig:7}).

We have used a simple line smoothing algorithm called Chaikin’s Corner Cutting algorithm \citep{chaikin1974algorithm}, which involves removing the intermediate joints and bones, followed by adding more joints to it, and finally connecting the newly created joints with new bones. Since this algorithm manipulates the joints data, the system subsequently updates DNA data structures related to joints and bones. At present, the system only allows a maximum of three levels of smoothness, to avoid performance overhead.
Another limitation of the smoothing algorithm is that it considers all the bones of the body part. In future, we plan to provide tools so that the artist can smooth a sub-set of the bones of the body part.

\subsubsection{Body part extension (joints lineage extension).}
We have provided tools using which the artist can view a body part being extended with more bones appended to it. This allows artists to visualize a body part growing in real-time. Our system extends the body part adding more joints at the end of the body part (Figure \ref{fig:6}). Another experimental approach we aim to implement in future would be to embed new joints within the body part joints lineage, and then adjusting the size of the body part accordingly. Similarly, a skeletal body part’s joint’s lineage can be shortened by using tools that can remove joints from the end of the lineage.

\subsubsection{Growing Additional body parts over other body parts.}
Supernatural creatures can often depict body parts that grow other body parts over other body parts such as the figure below, where the several arms are stemming out of the main arms.
Our system provides tools to generate a group of body parts stemming out an existing body parts such as upper limbs, backbone etc. This feature is inspired from skeletal features such as ribs, teeth etc. The artist can choose a 
range for the number of body parts to be grown/generated over other body parts, and the trend of generation of body parts. This triggers the system to choose a random number of grouped body parts from the range specified by the artist and attach these over an existing body part. The way a grouped body part appears over an existing body part is called as Generation Trend. We have experimented with two generation trends: solo, and collective trend, as shown in Figure \ref{fig:4}, where (c) shows a single bodypart added using the \textit{solo trend}, and (d) shows a collection of bodyparts added using the \textit{collective trend}.

\subsubsection{Body part cloning.}
Cloning or duplicating 3D objects is an indispensable feature of many 3D modelling applications. Our system provides tools to clone a body part and inspect it separately. The artist can choose to clone part or whole of the skeleton and generate several mutations of the body parts. This has proved to be a very useful feature for the artist when there is a need to explore several major or minor mutations for part of the skeleton.
We have implemented two types of cloning methods. The first method is guided by cloning the DNA, while the second is a hybridization between geometry and DNA cloning. DNA guided cloning involves making a duplicate of the DNA for the cloned body part, and then computing the JATs. Hybrid cloning involves first duplicating  the joints based on their positions and orientations, and then generating the bones. The initial steps in both algorithms are followed by body part attachments, bulkiness, densification, smoothness, and finally mirroring the body part.

\section{Evolutionary Game Theory Module}
We propose to use Evolutionary Game Theory (EGT) as an engine for selecting, from a set of creature shapes generated by the first component, those that are most suitable  for the intended environment that they are intended for.  
In general, the generated creatures are represented by a vector $V$ (see Figure \ref{fig:overall-system}). 
Although we focus below on an example as proof of concept, the EGT methodology described below is suitable for the general application.

\subsection{Evolutionary Game Dynamics Engine}
We resort here to Evolutionary Game Theory methods for finite populations, for studying frequency-dependent and long-term evolutionary dynamics of various body sizes  \citep{key:imhof2005}. In this context, individuals'  payoff represents their \emph{fitness}, and  evolutionary dynamics is shaped  by  learning dynamics \citep{key:Sigmund_selfishnes}, assuming that more fit  players will reproduce more. 
We use  the pairwise comparison rule \citep{traulsen2006} to model this, where an individual $A$ with fitness $f_A$ adopts the strategy of another one $B$ with fitness $f_B$ with probability given by the Fermi function, 
$P_{A \rightarrow B} = \left(1 + e^{-\beta(f_B-f_A)}\right)^{-1}.$ 
The parameter  $\beta$ stands for the intensity of selection. In line with previous works and human behavioural experiments \citep{zisisSciRep2015,randUltimatum}, we set $\beta = 0.1$. 

\begin{figure*}
    \centering
    \includegraphics[width=0.7\linewidth]{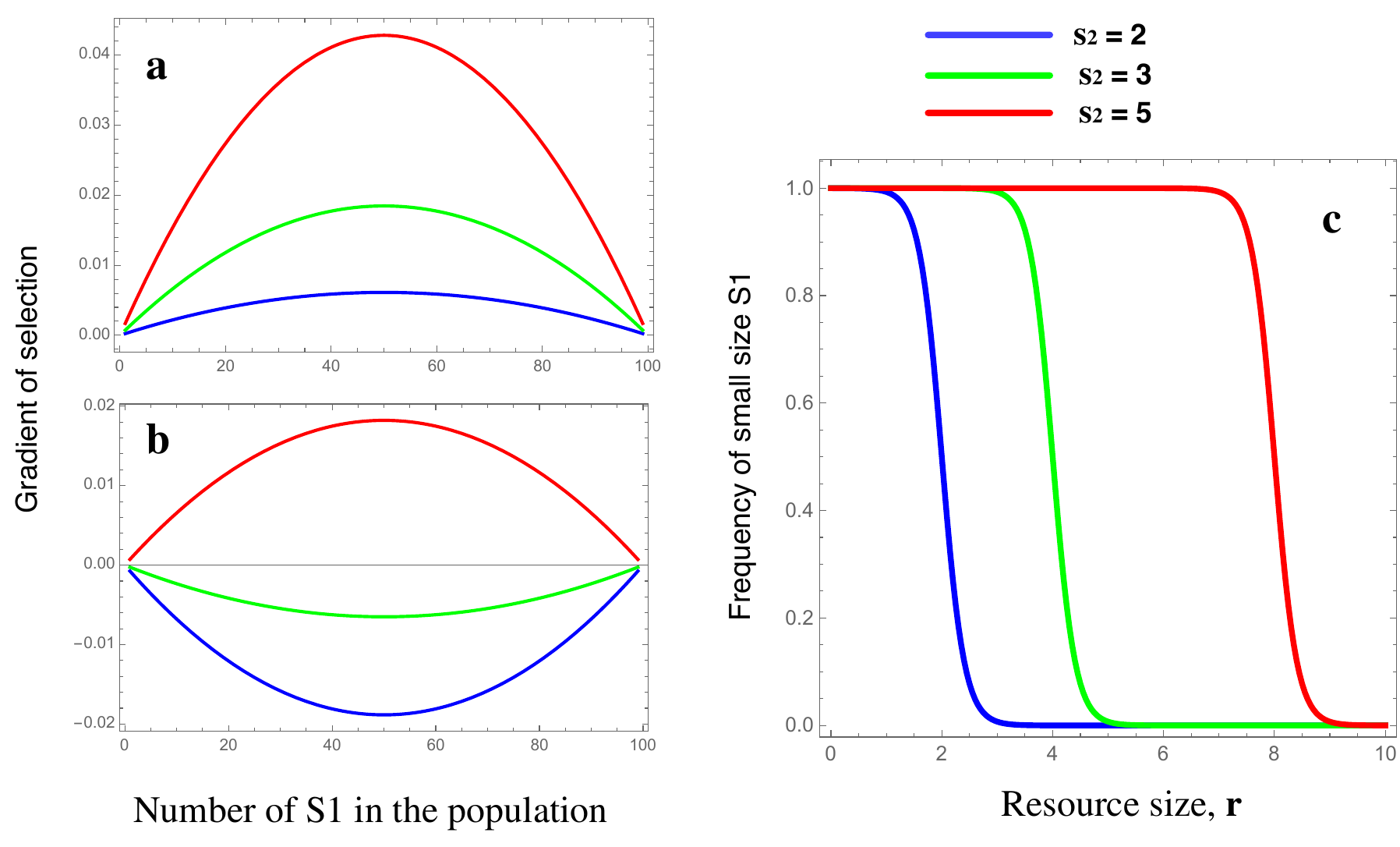}
    \caption{Evolutionary dynamics in a population of two types S1 (body size $s_1$ normalised to 1) and S2 (with varying body size $s_2$). Gradient selection (panels a, b) shows the direction of transition depending on the current composition in the population. Panel c shows the long-term frequency of small body size individuals, as a function of resource size, $r$. We observe that the smaller the resource, the more evolutionarily viable the small body size trait. Other parameters: $a = 1$, population size $N = 100$; selection intensity   $\beta = 0.1$. }
    \label{fig:markov}
\end{figure*}
 
In the absence of  behavioural exploration or mutations, end states of evolution inevitably are monomorphic. That is, whenever such a state is reached, it cannot be escaped via imitation. Thus, we further assume that, with some mutation probability, an individual  can  freely explore its behavioural space.  In the limit of small mutation rates, the behavioural dynamics can be conveniently described by a Markov Chain, where each state represents a monomorphic population, whereas the transition probabilities are given by the fixation probability of a single mutant. The resulting Markov Chain has a stationary distribution, which characterises the average time the population spends in each of these monomorphic end states.

Suppose there exist at most two strategies in the population, say, $k$ individuals using strategy A ($0 \leq k \leq N$)  and $(N-k)$ individuals using strategies B. 
Let us denote by $\pi_{X,Y}$  the payoff an individual using strategy  $X$ obtained in an interaction with another individual using strategy  $Y$ (as given in the payoff matrix in Equation (\ref{payoffmatrix}) below).
Hence, the (average) payoff of the individual that uses  A (similarly for B) can be written as follows, respectively, 
\begin{equation} 
\label{eq:PayoffB}
\begin{split} 
\Pi_A(k) =\frac{(k-1)\pi_{A,A} + (N-k)\pi_{A,B}}{N-1}.
\end{split}
\end{equation} 
Now, the probability to change the number $k$ of individuals using strategy A by $\pm$ one in each time step can be written as \citep{traulsen2006} 
\begin{equation} 
T^{\pm}(k) = \frac{N-k}{N} \frac{k}{N} \left[1 + e^{\mp\beta[\Pi_A(k) - \Pi_B(k)]}\right]^{-1}.
\end{equation}
As a useful quantity, we  calculate the gradient of selection
\begin{equation} 
G(k) = T^{+}(k) - T^{+}(k),
\end{equation}
which indicates, at each state of the population, whether A is more or less likely to become more frequent. 

The fixation probability of a single mutant with a strategy A in a population of $(N-1)$ individuals using B is given by \citep{Karlin:book:1975,key:imhof2005}
\begin{equation} 
\label{eq:fixprob} 
\rho_{B,A} = \left(1 + \sum_{i = 1}^{N-1} \prod_{j = 1}^i \frac{T^-(j)}{T^+(j)}\right)^{-1}.
\end{equation} 
For a two strategy model as considered below, we can calculate the frequency of A \citep{key:imhof2005,han2018cost}: $$f_A = \rho_{B,A}/(\rho_{B,A}+\rho_{A,B}).$$

 \begin{figure*}[t]
    \centering
    \includegraphics[width=0.7\linewidth]{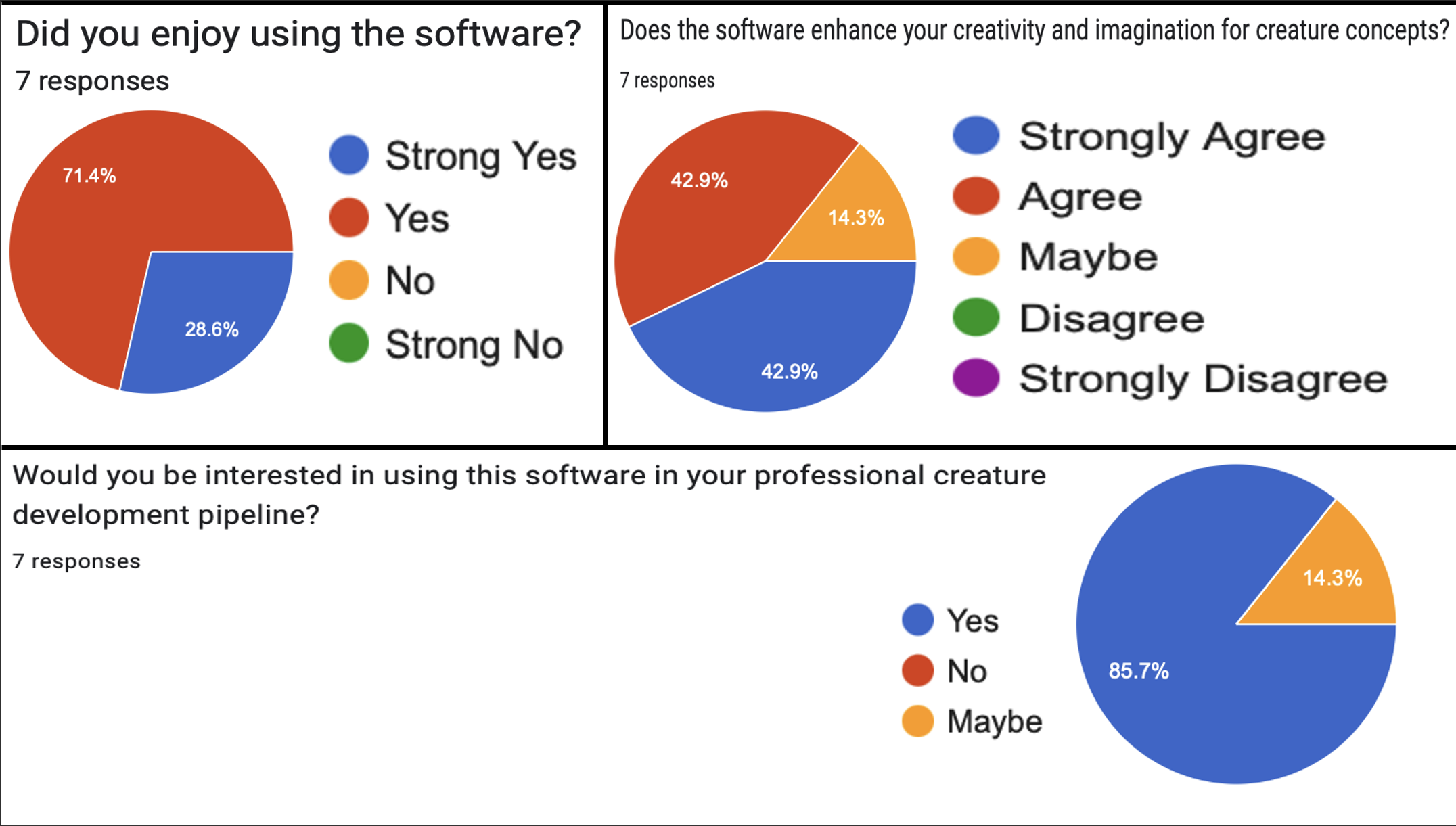}
    \caption{Evaluation feedback received from participating artists on their experience using the Skeleton Design Module (SDM). The feedback reflects exploratory user impressions and should not be interpreted as a large-scale or controlled evaluation of usability or creative impact.}
    \label{fig:eval}
\end{figure*}

\subsection{Models and Analysis}
In the following, as a proof of concept,  we consider that a creature's shape is characterised by its body size. We then demonstrate how EGT can be used to study evolutionary viability of a creature depending on different environment factors such as resource scarcity and  population composition.
We  consider a well-mixed population of $N$ individuals who can have either a small size ($s_1$)  or a larger one ($s_2 > s_1$).  The individuals compete in pairs for a limited resource, $r > 0$, where the player with the  larger body  will claim it. On the other hand, each individual needs a maintenance cost of the body, which is a function of the body size $s$, $f(s)$. It is  assumed to be an increasing function of $s$. In the general case where a creature shaped is determined by an extended vector $V$, $f$ would be a function of $V$. 

A larger body size gives a greater chance of winning a competition, but requires a larger maintenance cost. Thus, we ask in our analysis when a small/large body size is more fit to the environment depending on the resource and population composition.

\subsubsection{Two player game with two strategies.}
Let us consider a model with  two strategies, S1 (size $s_1$), and S2 (size $s_2$), where $s_1 < s_2$. They payoff matrix for these two strategies can be written as follows (for row player)
\begin{equation}
\label{payoffmatrix}
     \bordermatrix{~ & S1 & S2\cr
                  S1 & \frac{r}{2}-f(s_1) & -f(s_1) \cr
                  S2 & r-f(s_2) & \frac{r}{2}-f(s_2)  \cr
                 }. 
\end{equation}

A useful  measure to compare the two strategies is which transition probability is  stronger between them, called risk dominance \citep{key:Sigmund_selfishnes}. The condition for  S1 to be risk dominant  against S2 is
$$ f(s_2) - f(s_1) > r/2.$$
For the purpose of illustration, let us consider  a linear function of the body maintaining cost: $f(s) = a \times s \ (a > 0)$. Note however that more realistic function describing the relationship between body maintaining cost and body size can be estimated, for instance, from expert knowledge or  data collection, see e.g. \citep{blanckenhorn2000evolution}. Thus, we obtain 
$$r < 2a(s_2-s_1).$$
That is, a small body size is more likely to evolve if the resource is sufficiently scarce, given the body sizes' relative difference.  
Figures \ref{fig:markov}a,b provide numerical simulation results showing the direction of the gradient selection, allowing us to determine the likely direction of the dynamics  depending on the current composition in the population. We also show the long-term frequency of the individuals with small body size in the population, depending on the resource size, $r$. In line with the analytical condition above, we observe that the smaller the resource, the more evolutionarily fit the small body size trait is. 

Our analysis above can be readily generalised to multi-player competition and when there are more than two traits (i.e. body sizes) in the population. We have used well-mixed populations and plan to study more realistic networks or environments such heterogeneous networks \citep{barabasi:1999aa,santos:2008:nature,cimpeanu2019exogenous,song2026network} and hybrid systems \citep{andras2018trusting,HanetalTrust2021,guo2023facilitating,zimmaro2024emergence}, as they can significantly influence  evolutionary outcomes. Overall, given the nature of the environment, existing EGT methods can be used  to select  fittest creatures, potentially with support of agent-based simulations for complex scenarios \citep{adami2016evolutionary,powers2018modelling,sayama2015introduction,han2026social}. 



\section{Evaluation}
We conducted a preliminary, exploratory evaluation of the software with a small number of artists. Participants were invited to video or in-person meetings, where they could use and test the system through its graphical user interface (GUI; Figure~\ref{fig:2}). After trying the software, participants provided feedback through a Google Forms questionnaire. Figure~\ref{fig:eval} presents selected responses.

The feedback offers an initial indication of how artists perceived the system and its potential role in creature-design workflows. However, because the evaluation involved only a small number of participants and was not designed as a controlled study, these responses should be interpreted as exploratory user impressions rather than evidence of broad usability or creative benefits. We plan to conduct a more systematic evaluation of an extended version of the software, using a larger and more diverse group of artists and clearly defined evaluation criteria.


\section{Conclusions and Future Work}

We have presented the Skeleton Design Module (SDM), a prototype toolkit for generating and manipulating 3D creature skeletons. The system uses a custom-built DNA dictionary to support variation in creature body parts and provides an interface intended for creature concept artists. In its current form, the SDM demonstrates the potential of procedural generation to help artists explore alternative designs with less manual modelling effort.

The work also includes an evolutionary game theory (EGT) model. However, the SDM and EGT model are currently separate proof-of-concept components: the EGT model does not evaluate or guide the generation of skeletons. The current prototype also does not assess the biological or functional plausibility of the generated designs. User feedback was exploratory and based on a small sample; therefore, the results demonstrate system functionality and initial user impressions, rather than validated improvements in creativity, usability, or creature viability.

Several limitations and opportunities for future work remain. The user interface requires further refinement to provide a more fluid and practical design experience. We also plan to develop a Muscle Design Module (MDM) to extend the skeletons with muscular forms. Another direction is to investigate integration between the SDM and EGT model, so that evolutionary simulations can inform or respond to generated creature designs. The EGT model could also be extended to represent additional creature traits, such as brain size and number of limbs, along with their associated maintenance costs, and to explore a wider range of environmental conditions, including population structures and resource diversity. Existing EGT tools, such as those described in \citep{fernandezegttools}, may support this work.

Future evaluations should examine usability and creative support with a larger and more diverse group of users. Further studies will also be needed to assess the functional or biological plausibility of generated designs and to determine whether integrating the EGT model provides meaningful benefits to the design process.

\bibliographystyle{apalike}
\bibliography{refs} 

\end{document}